# The inelastic scattering of dark matter massive particles on the $^{178m2}Hf$ isomer followed by the population of $8^-_2$ band excited states

**Vladimir Kirischuk[1]*, Sergei Drapey[1], Mykola Strilchuk[1] and Sergei Kirischuk[2]**

[1] *Institute for Nuclear Research, Nauky Av. 47, 03028 Kyiv, Ukraine*

[2] *Institute of Physiology, University Medical Center of the Johannes Gutenberg University, Duesbergweg 6, 55128 Mainz, Germany*

* E-mail address: *kirisch@mpca.kiev.ua*

**Abstract**

New results of the experimental search for dark matter using the $^{178m2}Hf$ isomer are presented. This time, to measure the $\gamma$-spectra of the $^{178m2}Hf$ isomer target, an anti-Compton spectrometer was used in the $\gamma$-$\gamma$ coincidence mode. The sensitivity of our experiment has happened to be insufficient to detect the existing, but very weak branch of the spontaneous decay of the $^{178m2}Hf$ isomer, which is accompanied by the population of $11^-$ excided state of $8^-_2$ band. At the same time, for the area of $\gamma$343.3 keV peak, which corresponds to the transition that depopulates this state, we have obtained an estimate of $972 \pm 240$ counts, i.e. approximately at the confidence level of $4\sigma$. Therefore, detecting the enhancement of such spontaneous decay of the $^{178m2}Hf$ isomer may be a more promising approach to searching for dark matter. Further progress of such experimental and computational efforts is discussed.

## 1. Introduction

The existence of dark (in other words, invisible) matter (DM) has been reliably established by various observations from galactic to cosmological scales. However, these observations only indicate the total mass of DM and its spatial distribution. Therefore, to understand what DM really is, we critically need (or at least highly desire) to detect other possible interactions of DM with ordinary matter.

The DM field has undergone a rather rapid evolution in recent years. Many of the theoretical biases and simplifications that dominated particle physics until about a decade ago can no longer be justified today. The reconsideration of these theoretical assumptions has also been prompted by the fact that they have not found any positive confirmation at colliders, where experimental searches have made significant progress since the start of the Large Hadron Collider. In addition, the weakly interacting massive particles (WIMP) hypothesis itself has come under scrutiny, and its viable parameter space has reduced significantly over the past two decades. Even the once widespread implicit assumption that DM is a new elementary particle is now being revised.

The lack of experimental evidence for non-gravitational interactions may indicate that DM is beyond our current understanding. As a result, the scientific community is more carefully investigating other possibilities that have received less attention so far. The current status of numerous DM searches (both direct and indirect) is covered comprehensivly in [1].

The prospects for using long-lived nuclear isomers to search for DM are discussed in [2]. The $^{178m2}Hf$ isomer, while it has a rather long half-life ($T_{1/2} = 31$ years) [3], stands out among other long-lived nuclear isomers with a rather large excitation energy ($E = 2446.05$ keV) [3]. Consequently, in the case of the $^{178m2}Hf$ isomer such experimental search for DM might be at least as sensitive, as in the case of the $^{180m}Ta$ isomer. Really, the excited levels of $^{178}Hf$, populated during the inelastic scattering of DM massive particles, can decay with the emission of high energy $\gamma$-rays. It is much easier and more reliable to detect $\gamma$-ray peaks in the measured spectra at high energies due to much better background conditions.

In fact, experimental searches for DM using long-lived nuclear isomers are aimed at detecting the population of the corresponding excited levels, which are not populated during the spontaneous decay of these isomers. Further, using model calculations, it is possible to obtain constraints on the inelastic cross section on nucleon $\sigma_n$ and thereby assess the sensitivity of such experiments and compare them with the capabilities of other DM search approaches.

Unfortunately, such model calculations require the adoption of certain assumptions, since the data necessary for their implementation are simply absent. In a first approximation, the scattering rate of DM particles on nuclear isomers dS/dt can be related to the inelastic cross section on nucleon $\sigma_n$ by a simple formula:

$$dS/dt = \sigma_n \times (\rho_\chi/M_\chi) \times v_\chi \qquad (1)$$

where $\rho_\chi$ is the density of DM particles in space (the symbol $\chi$ indicates any DM candidate – WIMP, iDM or SIDM particle), $M_\chi$ is the mass of a DM particle, and $v_\chi$ is the speed of movement (relative to the detecting system) of DM particles. In fact, $\rho_\chi/M_\chi$ means the specific density (number per unit volume) of DM particles.

The average DM velocity $v_\chi$ in the Earth frame can be approximated as the vector sum of the Sun's velocity with respect to the Galactic halo and the Earth's orbital velocity around the Sun. But we could only guess about the density of DM particles in space and the mass of a DM particle. At the same time, the velocity of DM particles relative to the Earth should change synchronously with the Earth's position relative to the Sun. The resulting annual modulation of the counting rate associated with the induced gamma-ray peak provides a powerful signature to distinguish a DM signal from a possible time-independent background.

There is another aspect of the correct assessment of the sensitivity of searches for DM using long-lived nuclear isomers. In most models, it is assumed that DM particles do not have enough energy to excite atomic nuclei. Therefore, in the process of scattering on isomers, such particles can only take away some energy or some number of units of momentum from the isomer. As a result, it may become possible to stimulate the decay of the isomer to some high-excited level of $^{178}Hf$. Given that, for DM candidates, masses around the TeV scale are often considered (which is about three orders of magnitude greater than the mass of a nucleon), in such stimulated isomer decay, DM particles (unlike, for example, $\gamma$-rays) can take away many units of momentum. Therefore, this high-excited level of $^{178}Hf$ may turn out to be low spin enough to decay directly to the ground or first excited level of $^{178}Hf$. If so, the energies of the corresponding $\gamma$-rays may be somewhere in the region of 2 MeV. This significantly enhances the prospects for the DM search using long-lived nuclear isomers and the possibility of detecting such inelastic scattering.

Indeed, scattering of a DM particle on an isomer can increase the probability of such stimulated isomer decay by orders of magnitude. However, if the spontaneous decay of the isomer to the corresponding level of the atomic nucleus is forbidden (or inhibited) by many orders of magnitude, then the chances of experimentally detecting such process may still be close to zero.

Therefore, perhaps more promising is the search for strengthening the already existing branch of spontaneous decay of the isomer. Of course, the detection of rare phenomena will be most sensitive, so to say, at “zero background”. But if spontaneous decay branches were detectable almost at the edge of experimental possibilities, then such approach might have reasonable chances of success. And the $^{178m2}Hf$ isomer provides us such a chance, since it has a very weak branch of spontaneous decay [3-4].

## 2. Experimental details and results

The population of $8^-_2$ band excited states as a result of the inelastic scattering of DM massive particles on the $^{178m2}Hf$ isomer was not considered earlier [5-8] due to the fact that there is reliably detected spontaneous decay of the isomer [4] through the $13^-$ level of $8^-_1$ band to the $11^-$ level of $8^-_2$ band by $\gamma$231 keV transition (Fig. 1). Further this decay occurs at the $11^-$ and $10^-$ levels of $8^-_1$ band by $\gamma$-transitions with energies of 343 and 601 keV, respectively. Because of this, we have, albeit very insignificant, but still natural limitation on the sensitivity of such experiments.

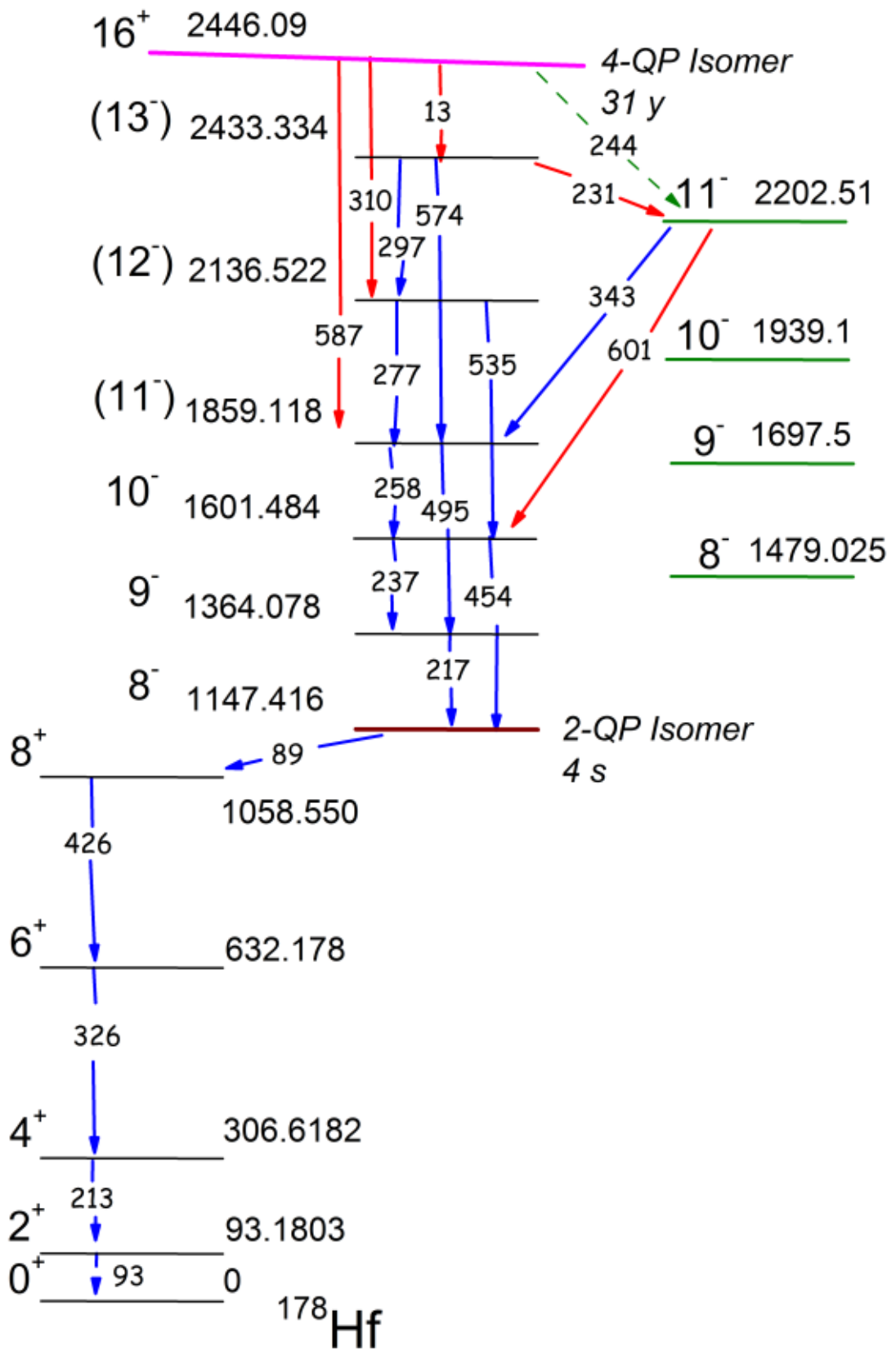

Fig. 1. Scheme of the $^{178m2}Hf$ isomer spontaneous decay [3]. Transitions that were detected during the decay of the isomer are marked in blue, and those that were not observed in the measured spectra are marked in red. Possible DM-induced $\gamma$244 keV transition populating $11^-$ level of the $8^-_2$ band with the energy of 2202.4 keV is shown by dashed dark green arrow.

The probability of such branch of spontaneous decay of the isomer involving the $8^-_2$ band is very low, since the intensity of the detected transition with an energy of 231 keV, which populates the $11^-$ level of the $8^-_2$ band, was around $10^{-4}$ of transition intensities for the main branch of spontaneous decay along the $8^-_1$ band. In addition, the intensities of $\gamma$-transitions with energies of 343 and 601 keV, which depopulate the $11^-$ level of the $8^-_2$ band, within the limits of the obtained uncertainties turned out to be approximately the same and somewhere at the level of $5 \times 10^{-5}$ per isomer decay [4].

We carefully reviewed all $\gamma$-spectra that had been measured in our previous experiments [6-8]. In our experiment [7], about $2 \times 10^6$ counts were acquired in the $\gamma$495 keV peak, corresponding to the transition depopulating $11^-$ level of the band $8^-_1$ with the energy of 1859.118 keV, for about a month of measurements. Since the intensity of the weak branch of the spontaneous decay of the isomer through the $11^-$ level of the $8^-_2$ band is about $5 \times 10^{-5}$ of the main branch of spontaneous decay, the areas of the $\gamma$343 and $\gamma$601 keV peaks can be expected to be at the level of 100 counts. Therefore, taking into account the rather high natural background at low energies, detecting such weak branch of spontaneous decay of the isomer with our target, when its activity is less than 100 Bq, is practically impossible even in the case of the $\gamma$601 keV peak.

Another problem with our target is the presence of a number of other isomers and nuclides, some of which have a rather complex decay scheme and, accordingly, numerous $\gamma$-ray peaks. So, in the case of the $\gamma$343 keV peak, right next to it we have the most intense peak $\gamma$344 keV of $^{152}Eu$, which is definitely present in the target [9]. Fig. 2 shows two regions of the $\gamma$-spectrum acquired in our experiment [7]. For greater reliability, we recalibrated the spectrum in narrower energy ranges. When processing the spectrum, we fixed only the energy of the peaks we are interested in. The $\gamma$343 keV peak falls on the front tail of the much stronger peak and its area can hardly be reliably estimated for quite obvious reasons. In the case of the $\gamma$601 keV peak, the situation is much better, since the $\gamma$603 keV peak of $^{154}Eu$, which is also present in the target [9], is very weak and is located a little further away. Therefore, it is possible to estimate quite reliably that the area of this peak does not exceed 120 counts, and this confirms our expectations described above.

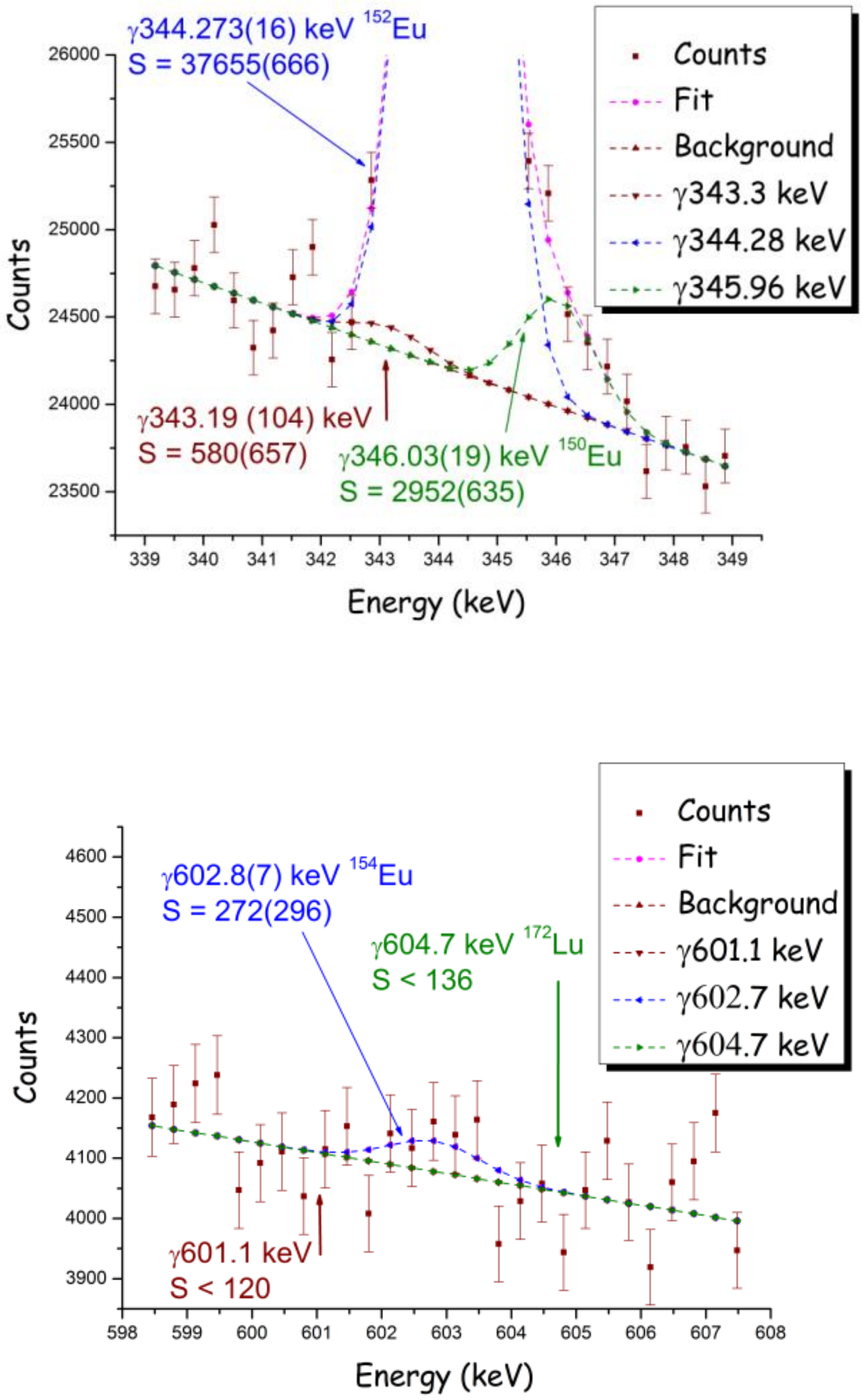

Fig. 2. Results of processing for the $\gamma$-spectrum measured by the anti-Compton spectrometer for about 1 month. Peaks of isotopes present in the target are marked in blue and dark green, while the $\gamma$343 keV (top) and $\gamma$601 keV (bottom) peaks that may indicate the very weak branch of the spontaneous $^{178m2}Hf$ isomer decay (and possibly the inelastic scattering of dark matter massive particles on the isomer) are in dark red.

However, we obtained the highest statistics when measuring spectra during the experiment [8] in ultra-low background conditions (Fig. 3). Here too, for better reliability, the spectrum was recalibrated in narrower energy ranges. When processing the spectrum, we fixed only the energy of the peaks we were looking for.

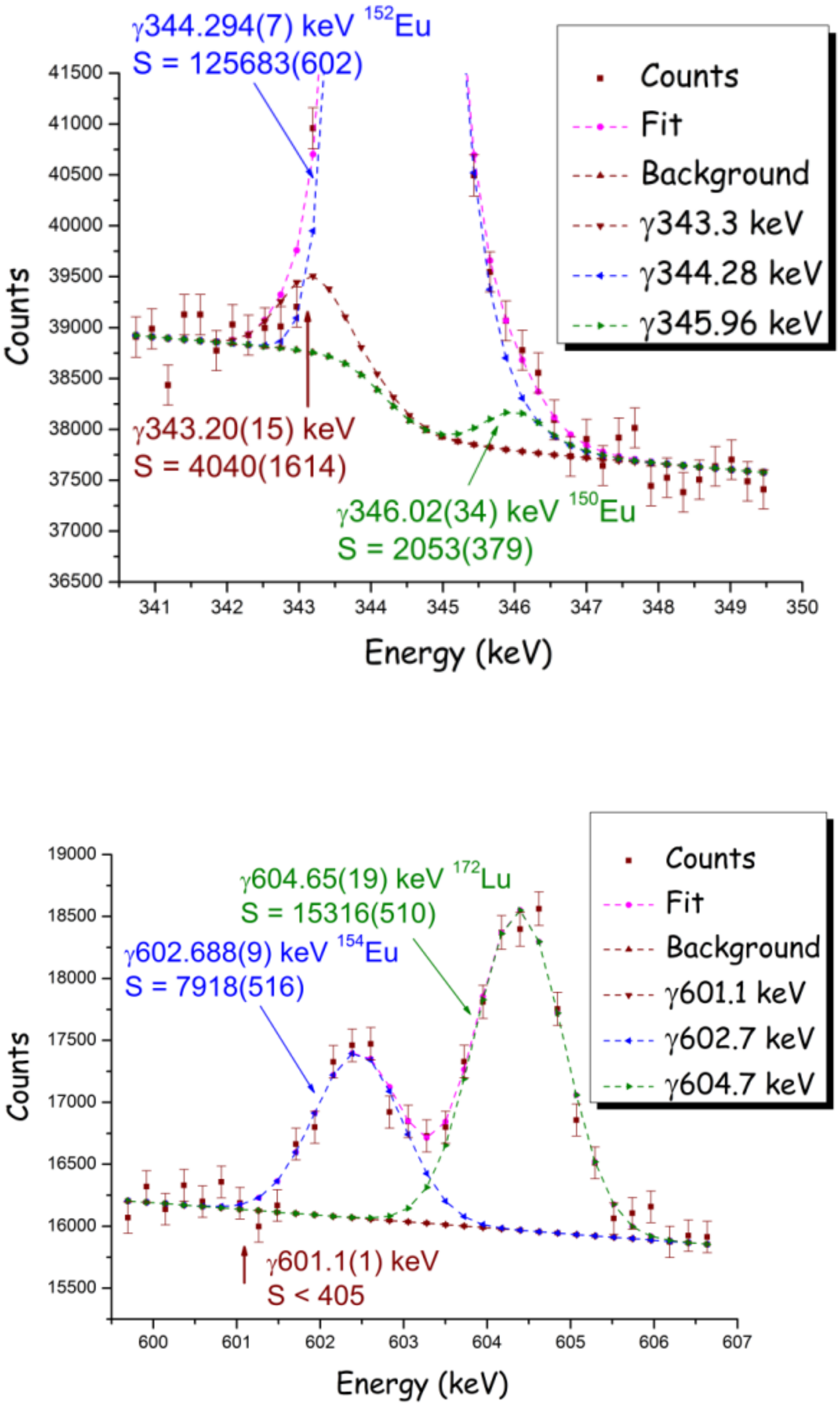

Fig. 3. Results of processing for the single $\gamma$-spectrum measured by BEGe detector (Gran Sasso) for about 1 month. Peaks of isotopes present in the target are marked in blue and dark green, while the $\gamma$343 keV (top) and $\gamma$601 keV (bottom) peaks are in dark red.

In this experiment, about $6 \times 10^6$ counts were collected in the $\gamma$495 keV peak. Therefore, regardless of some difference in detection efficiencies, the areas of the $\gamma$343 and $\gamma$601 keV peaks should not be more than 300 counts. As a result, even taking into account the ultra-low natural background in the conditions of an underground laboratory, we have failed to detect such weak branch of spontaneous decay of the isomer with our target as well.

Unfortunately, the anti-coincidence spectrum [7] does not provide any advantages either for the $\gamma$343 keV peak or for the $\gamma$601 keV peak. Using the anti-Compton spectrometer in the anti-coincidence mode, i.e. for its intended purpose, we could detect only DM-induced population of low-spin levels, which decay either to the ground state or to the first excited state of $^{178}$Hf (because the $\gamma$93 keV transition is strongly converted and together with the Hf X-rays we also suppressed it quite well with filters). Therefore, we tried to search for these two peaks that may indicate this very weak branch of the spontaneous $^{178m2}$Hf isomer decay (and possibly the inelastic DM scattering on the isomer as well) in the coincidence spectra.

Since in this study the anti-Compton spectrometer was used in the coincidence mode, only the GR1519 HPGe detector and the central NaI detector [10] designed specifically for the traditional $\gamma$-$\gamma$ coincidence measurements were in operation (Fig. 4). These detectors are arranged cup-to-cup with a small cavity between them for the target. In addition to the $\gamma$-$\gamma$ coincidence spectra, the single $\gamma$-spectra acquired by the HPGe detector were recorded.

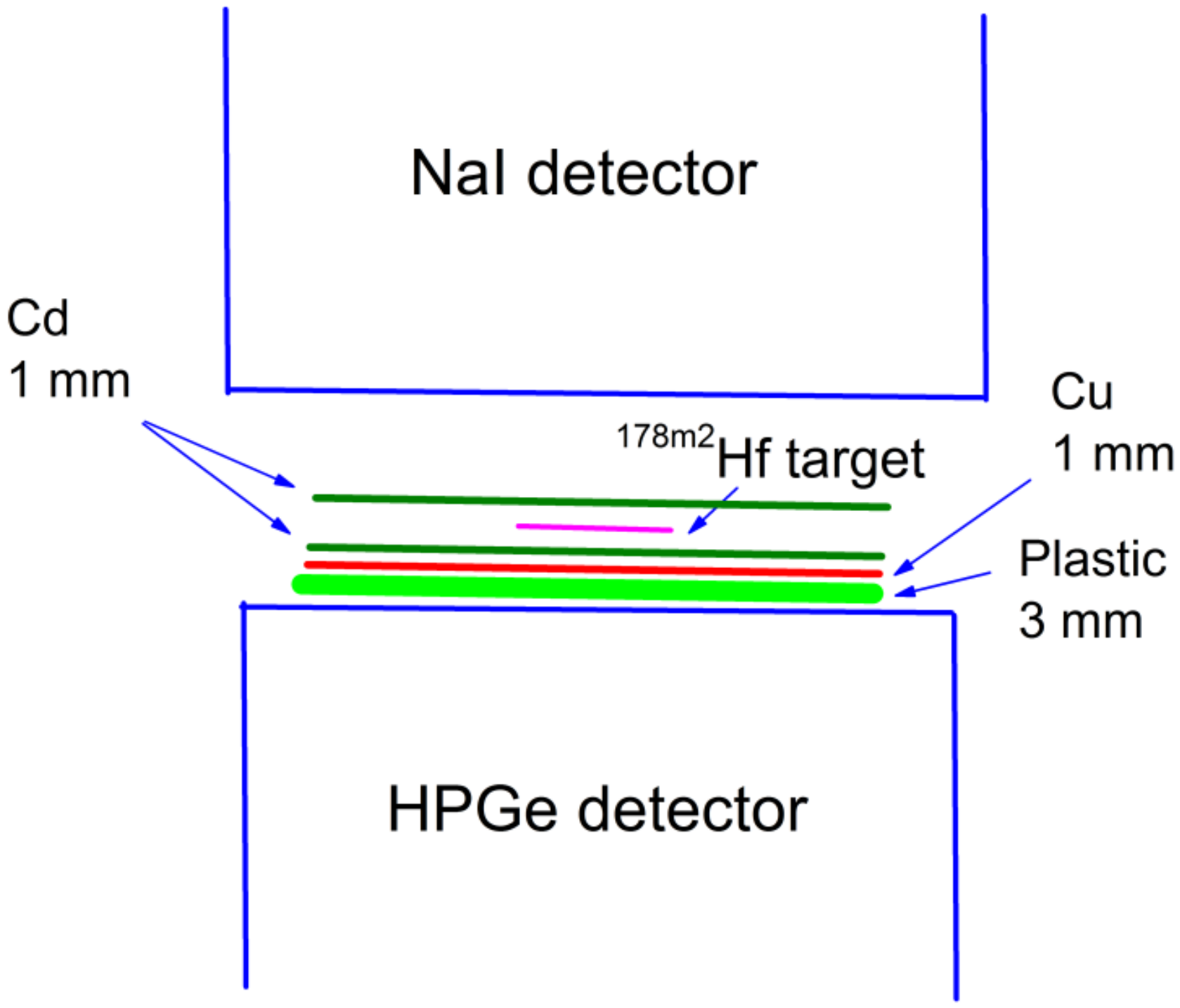

Fig. 4. Drawing shows the HPGe and one of the five NaI detectors used for coincidence measurements with the anti-Compton spectrometer.

The feature of the spontaneous decay scheme of the $^{178m2}$Hf isomer was taken into account (see Fig. 1), allowing simultaneous measurement of coincidences in both the $8^-_1$ band and the ground state band (GSB). For this, 210 - 220 keV energy gate was selected using the NaI detector to register the $\gamma$213 + $\gamma$217 keV gated coincidence spectra. As a result, the HPGe detector was able to record all $\gamma$-transitions that populate the excited levels from $4^+$ and above of the GSB, and the excited levels from $9^-$ and above of the $8^-_1$ band. Therefore, if the inelastic scattering of DM massive particles on the $^{178m2}$Hf isomer populates excited levels of $^{178}$Hf, which are not populated during the spontaneous decay of the $^{178m2}$Hf isomer, but which decay to the above-mentioned excited levels of the GSB and the $8^-_1$ band, then we will be able to detect the corresponding $\gamma$-transitions in the measured spectra of $\gamma$-$\gamma$ coincidences as well.

The total coincidence spectrum acquired in this experiment is shown in Fig. 5. Unfortunately, due to the quite natural coincidences of Compton Scattering – Photo Effect, many peaks of other isomers and nuclides present in our target also fall into the coincidence spectrum. So the sensitivity of the DM search for the $^{178m2}$Hf isomer remains very dependent on the energy of the $\gamma$-rays we are searching for.

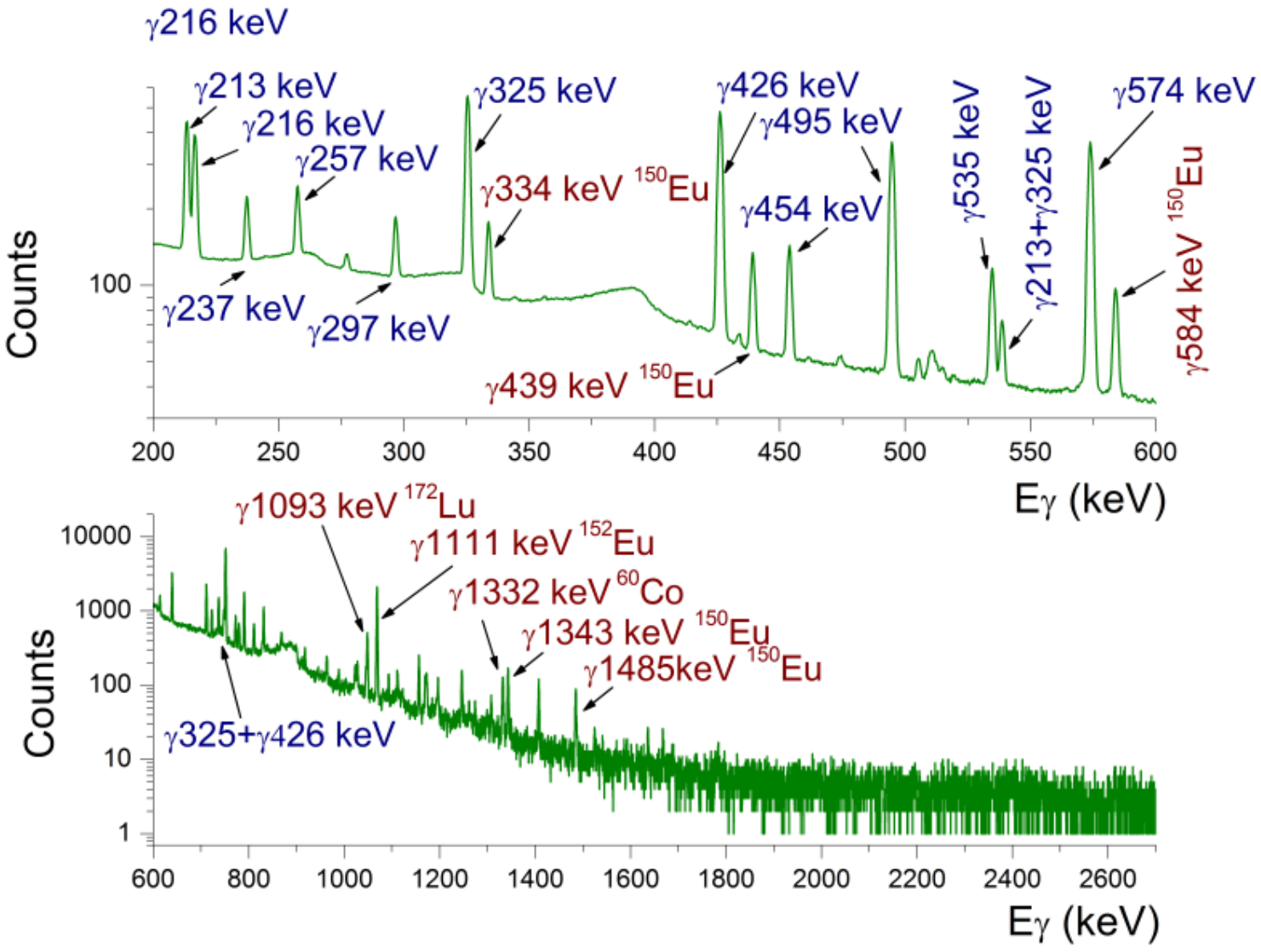

Fig. 5. $\gamma$-$\gamma$ coincidence spectrum of the $^{178m2}Hf$ isomer target. The isomer peaks and its sum peaks are marked in dark blue, while the background peaks and the strongest peaks of other isomers and nuclides present in the target are labelled in dark red.

In this case the background should also be much lower, and the $\gamma$-ray peaks from other isomers and nuclides present in our target [10] should be strongly suppressed. Fig. 6. presents fragments of spectra (single, anti-coincidence and coincidence ones), which were acquired for almost 23 days. It can be seen that in the region of the $\gamma$1460 keV peak of $^{40}K$ the background in the coincidence spectrum is lower than in the anti-coincidence spectrum and single spectrum by 7.5 and 35.9 times, respectively. But at the same time it is necessary to take into account the efficiency of detection as well, since the area of the $\gamma$495 keV peak in the coincidence spectrum is smaller than in the anti-coincidence spectrum and single spectrum by 2.9 and 12.1 times, respectively.

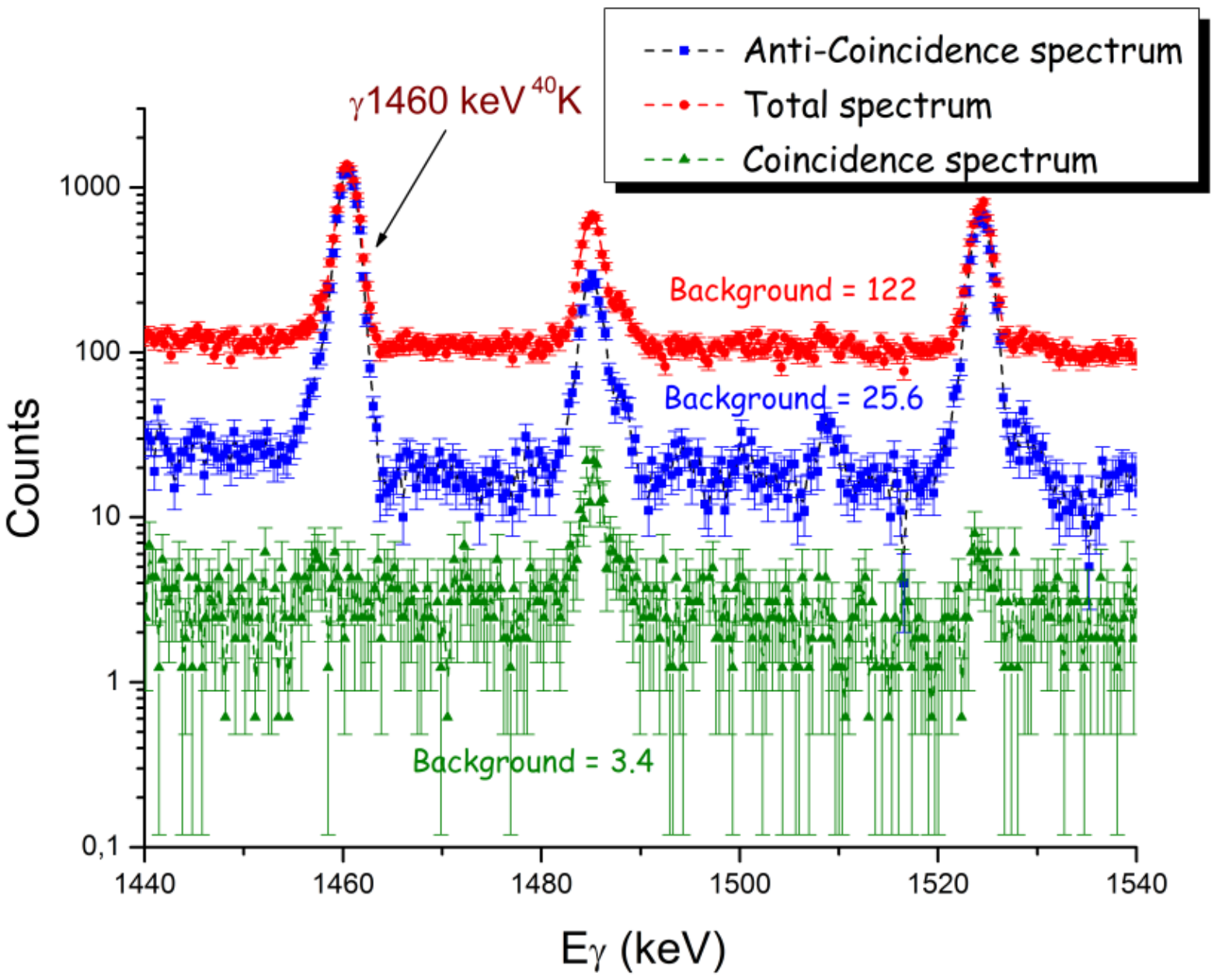

Fig. 6. Regions of the single, anti-coincidence and coincidence spectra acquired for almost 23 days.

It should be noted that the $\gamma$601 keV peak is also essentially suppressed in the $\gamma$213+$\gamma$217 keV gated coincidence spectra measured by us. The $\gamma$343 keV peak falls into the main cascade, while the $\gamma$601 keV peak - into the side cascade. Thus, the ratio of their intensities in our $\gamma$213 + $\gamma$217 keV gated coincidence spectra should be approximately 2.2. Taking into accound that their detection efficiencies are 0.0408 and 0.0248 (Рис. 7), correspondingly, the $\gamma$601 keV peak should be about 3.6 times weaker than the $\gamma$343 keV peak. As a result, we can hardly see it in our coincidence spectra. That’s why our attention was focused specifically on the $\gamma$343 keV peak.

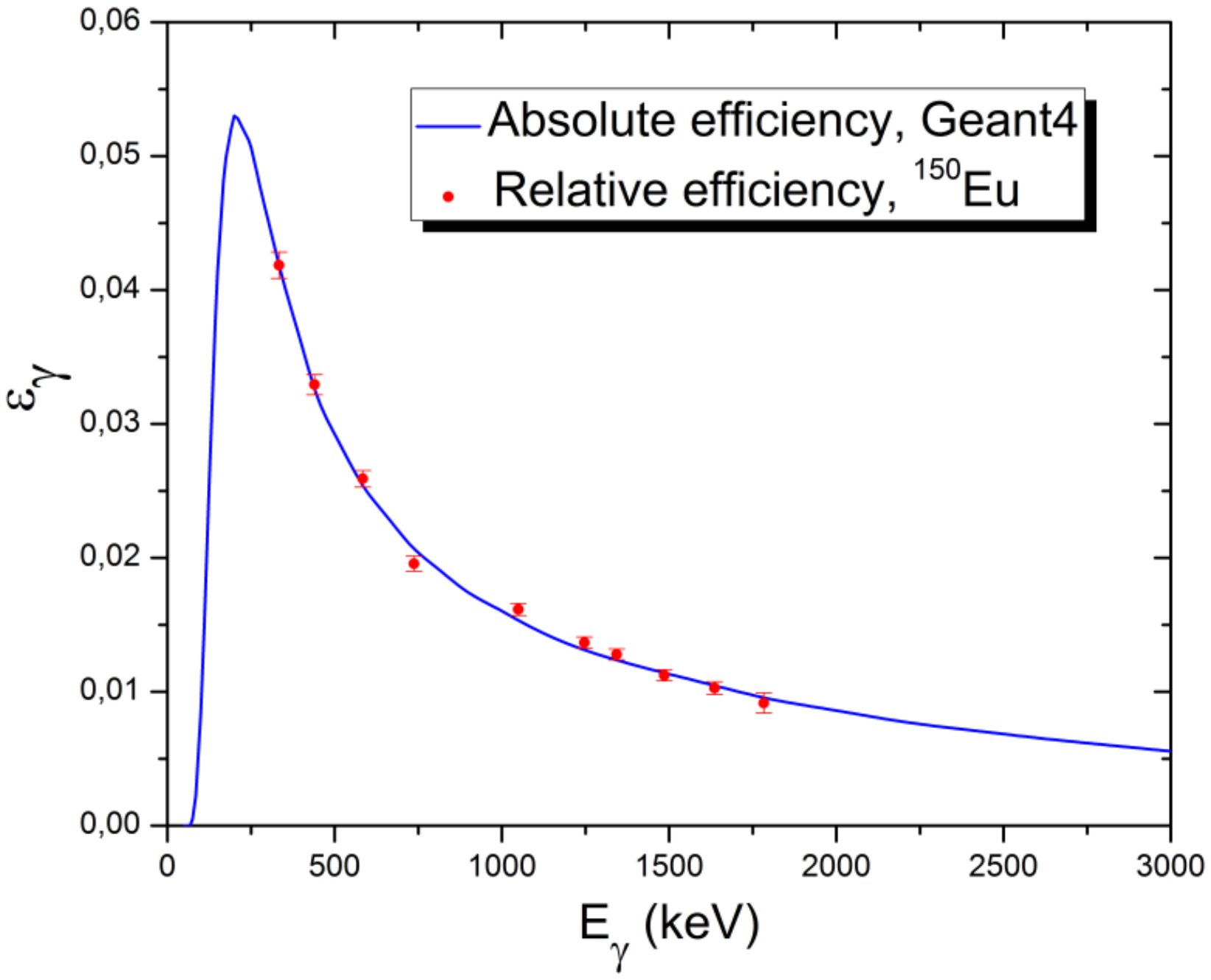

Fig. 7. Detection efficiencies obtained experimentally using $^{150}Eu$ peaks and calculated with the help of Geant4 simulation toolkit [11].

The origin of almost all $\gamma$-ray peaks observed in the acquired coincidence spectra (about 107) was determined, including numerous sum peaks of $^{150}Eu$, $^{152}Eu$, $^{154}Eu$ and $^{172}Hf$ ($^{172}Lu$). Only 9 $\gamma$-ray peaks remained undetermined - more precise measurements are needed for their unambiguous identification.

Initially, the coincidence spectrum was accumulated for about 44 days. Results of processing for the coincidence spectrum with $\gamma$343 keV peak are shown in Fig. 8. Additionally to the energy calibration, the spectrum was calibrated on the detector energy resolution, i.e. a curve of the FWHM dependence on the $\gamma$-ray energy was constructed. For this, all strong peaks in the spectrum that do not suffer from overlaps with other peaks are used. Thus, during processing, the FWHM for each peak was taken in strict accordance with its energy. For greater reliability, the spectrum was recalibrated on energy using two intense $\gamma$326 keV and $\gamma$426 keV peaks of $^{178m2}Hf$ isomer. When processing the spectrum, the energy of $\gamma$344 keV peak of $^{152}Eu$ was fixed, since it is known with high accuracy. The energy difference between the $\gamma$344 keV peak of $^{152}Eu$ and the peak we are looking for, as well as between the $\gamma$344 keV peak of $^{152}Eu$ and the $\gamma$346 keV peak of $^{150}Eu$, was also fixed. As a result, the $\gamma$343 keV peak could be present in the coincidence spectrum only at a confidence level of about $2\sigma$. Therefore, to obtain better results the coincidence measurements were continued.

It is worth noting here that in the spectrum measured at Gran Sasso (Fig. 3), we also detected this peak, and with a condidence level of about 2.5 $\sigma$. But in the single spectrum, unlike the coincidence spectrum, the $\gamma$344 keV peak of $^{152}Eu$ is orders of magnitude more intense, so the reliability and validity of such a result may raise serious doubts.

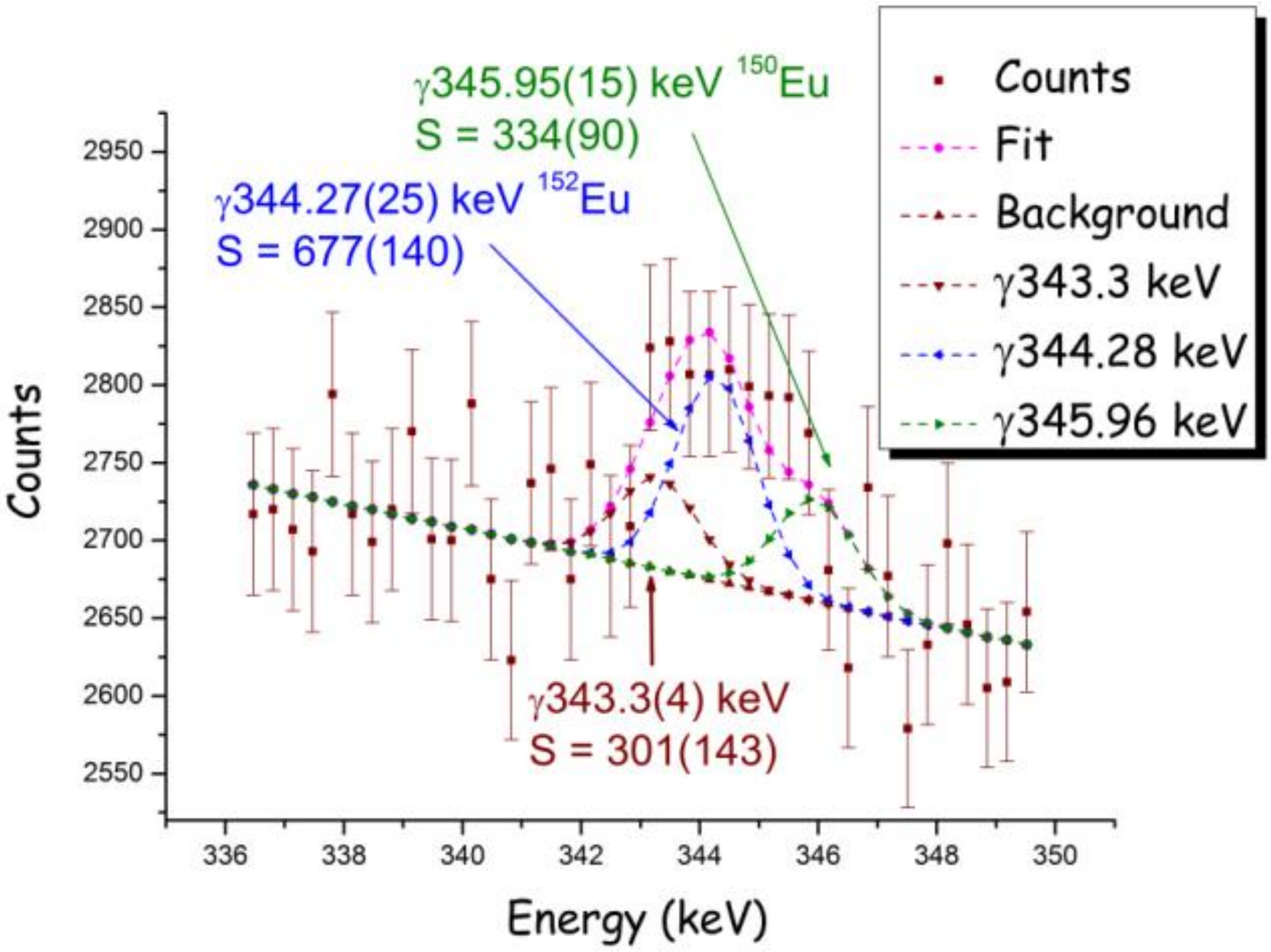

Fig. 8. Results of processing for the coincidence spectra measured by the anti-Compton spectrometer for about 1.5 months. Peaks of isotopes present in the target are marked in blue and dark green, while the $\gamma$343 keV peak is in dark red.

The full control of data quality over the run period was ensured by saving acquired $\gamma$-ray spectra every few hours. This allows us to detect in time all cases of change of the amplification in our $\gamma$-spectrometers, as this is immediately visible by the duplication of the strongest $\gamma$-ray peaks in the subsequently saved $\gamma$-spectra. In this case, the $\gamma$-spectrum accumulated for only a few hours when such an event occurred was simply deleted, and the $\gamma$-spectra acquired before and after the event were processed separately.

It is possible to do the so-called rebining, i.e. to fit the spectra with different amplification, as is usually done in other DM search experiments. The final result will of course be exactly the same, but sometimes this procedure makes sense. For example, for a graphical demonstration of the obtained result, it is better to show the total $\gamma$-ray peak, rather than several $\gamma$-ray peaks that are almost lost in the background.

Results of processing for the coincidence spectrum acquired during approximately 3 months where the $\gamma$343 keV peak is present are shown in Fig. 9. Similarly, the obtained coincidence spectrum was recalibrated for energy using two intense $\gamma$326 keV and $\gamma$426 keV peaks of the $^{178m2}$Hf isomer. And when processing the spectrum, both the energy of the $\gamma$344 keV peak of $^{152}$Eu and the energy difference between this peak and the peak we are looking for and the $\gamma$346 keV peak of $^{150}$Eu were fixed. Now, when statistics is improved by a factor of 2, the 343 keV peak may be observed at the confidence level of $4\sigma$. Naturally, this does not guarantee high enough reliability of this peak detection, but as a rule, peaks arising due to statistical fluctuations disappear with increasing measurement time.

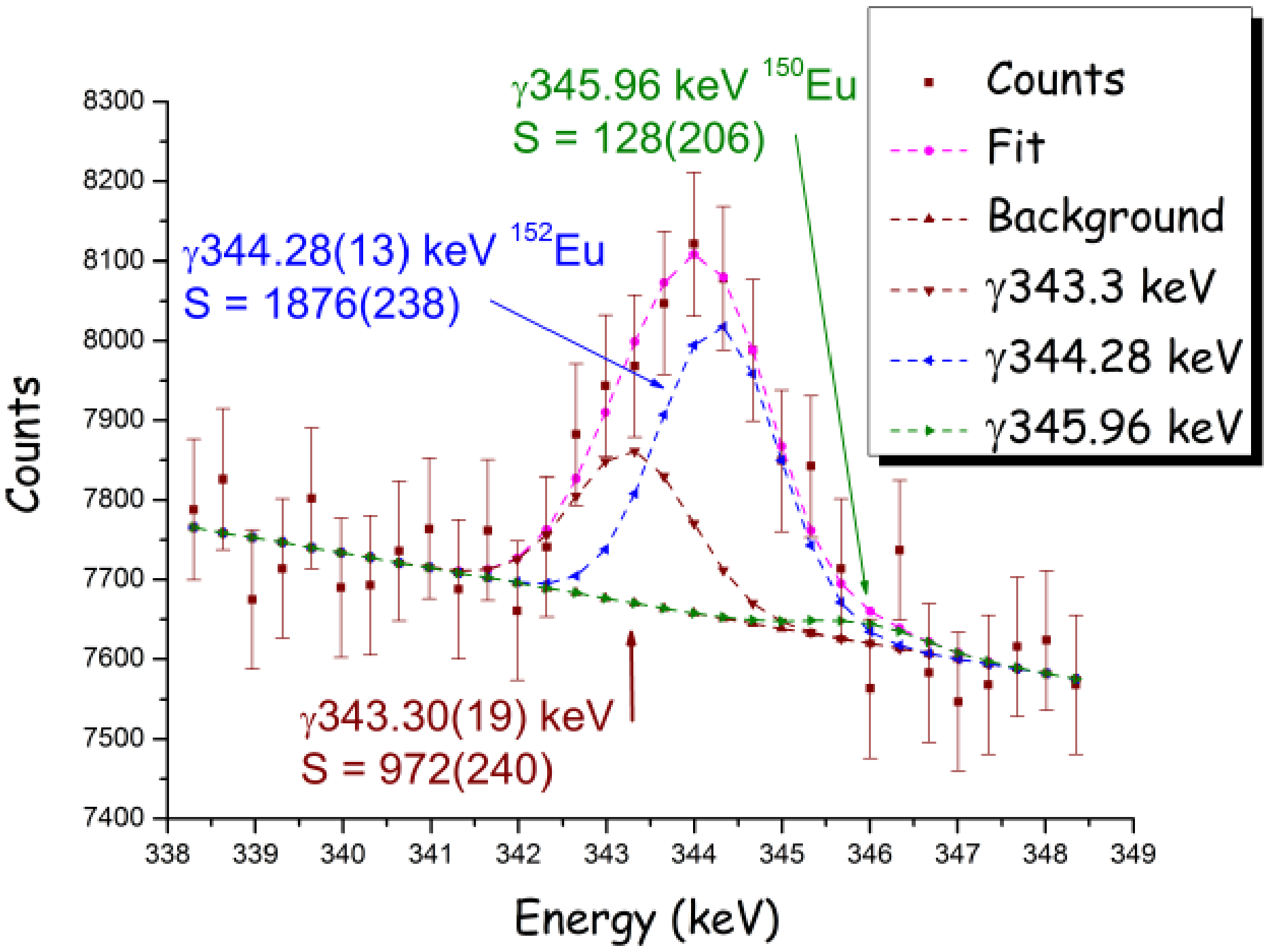

Fig. 9. Results of processing for the coincidence spectra measured by the anti-Compton spectrometer for about 3 months. Peaks of isotopes present in the target are marked in blue and dark green, while the $\gamma 343$ keV peak is in dark red.

As it was mentioned above, in our coincidence spectrum we can hardly detect the $\gamma 601$ keV peak since it should be about 4 times less intense than the $\gamma 343$ keV peak. In fact, its area is less than 174 counts (Fig. 10), which supports our previous estimates.

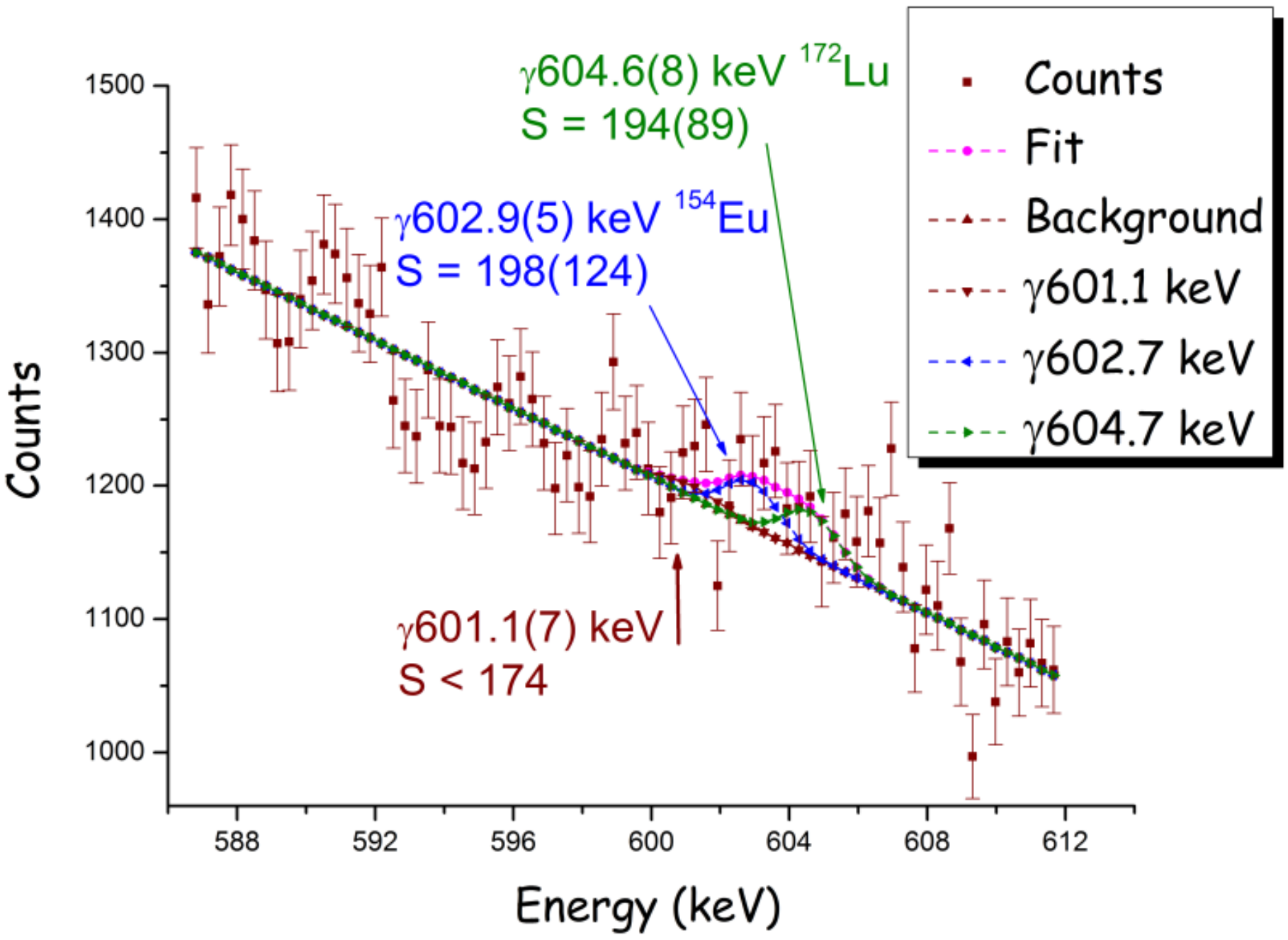

Fig. 10. Results of processing for the coincidence spectra measured by the anti-Compton spectrometer for about 3 months. Peaks of isotopes present in the target are marked in blue and dark green, while the $\gamma 601$ keV peak is in dark red.

## 3. Discussions

In fact, during the coincidence measurements carried out for about 3 months, in the total coincidence spectrum almost $7 \times 10^5$ counts were acquired in the $\gamma 495$ keV peak of the $^{178m2}Hf$ isomer. Taking into accound that detection efficiencies of $\gamma$-rays with the energy of 495 keV and 343 keV are 0.0295 and 0.0409 and their absolute intensities are 0.765 and $1.8 \times 10^{-5}$ [4], correspondingly, in the case of spontaneous decay of the isomer the area of the $\gamma 343$ keV peak should be somewhere around 23 counts. This is more than an order of magnitude less than what we actually acummulated in the peak. So this cannot be the result of spontaneous decay of the isomer.

It is also interesting that if the $\gamma 343$ keV peak does correspond to the spontaneous decay of the $^{178m2}Hf$ isomer, then there should also be a $\gamma 231$ keV peak, which corresponds to the $\gamma$-transition that populates the $11^-$ state of $8^-_2$ band. Moreover, the absolute intensity of the latter should be more than 3 times as high as the intensity of the $\gamma 343$ keV peak [4]. Since the detection efficiency of $\gamma$-rays with the energy of 231 keV is 0.0518 or almost 1.3 times higher than for 343 keV, the $\gamma 231$ keV peak area should be 4.2 times larger than the $\gamma 343$ peak area. Thus, if the $\gamma 343$ keV peak is due to the spontaneous decay of the $^{178m2}Hf$ isomer, then the $\gamma 231$ keV peak area should not exceed about 96 counts. In our coincidence spectrum, such peak is not visible at all, its area cannot exceed approximately 104 counts (Fig. 11) and it quite well confirms our estimate

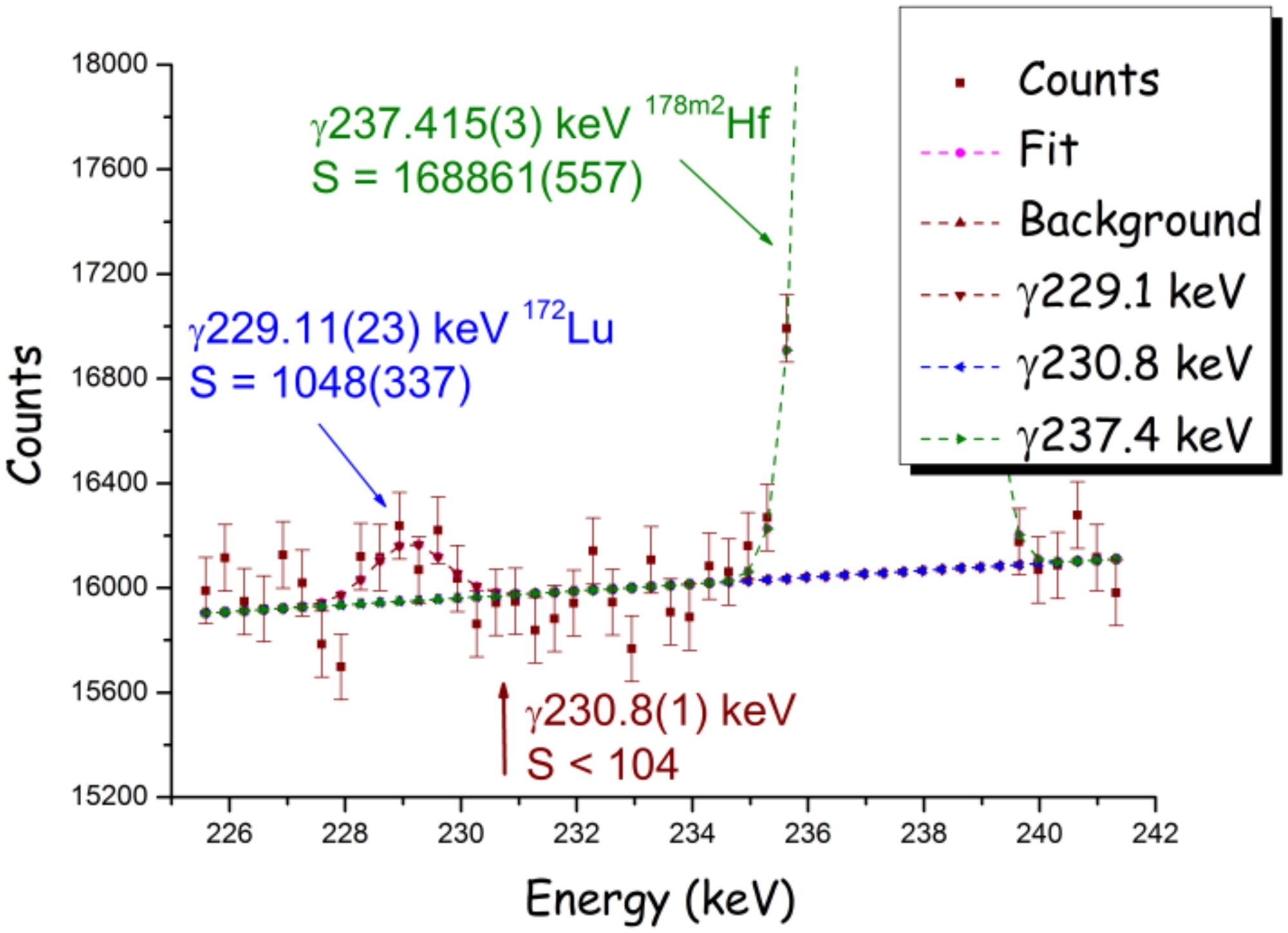

Fig. 11. Results of processing for the coincidence spectra measured by the anti-Compton spectrometer for about 3 months. Peaks of isotopes present in the target are marked in blue and dark green, while the $\gamma 231$ keV peak is in dark red.

It should be noted that there is another option for the origin of the $\gamma 343$ keV peak, namely, it could be the $\gamma 344$ keV peak of $^{101}Rh$, since this nuclide is also present in our target [9]. And although this peak firstly was detected in [12], but was not observed later in [13], we should better to consider the possibility of its existence. While the energy of this peak coincides with the energy of $^{152}Eu$ peak within the error range, due to the large uncertainty in energy it can also overlap with the $\gamma$343 keV peak. If this was the case, then there should also be the $\gamma$198 keV peak of $^{101}Rh$, which does not overlap with other peaks and is about 300 times stronger than the $\gamma$344 keV peak. However, in our final coincidence spectrum (measured for about 3 months) the area of this peak is approximately 524 ± 379 counts (Fig. 12), so we cannot see the $\gamma$344 keV peak of $^{101}Rh$.

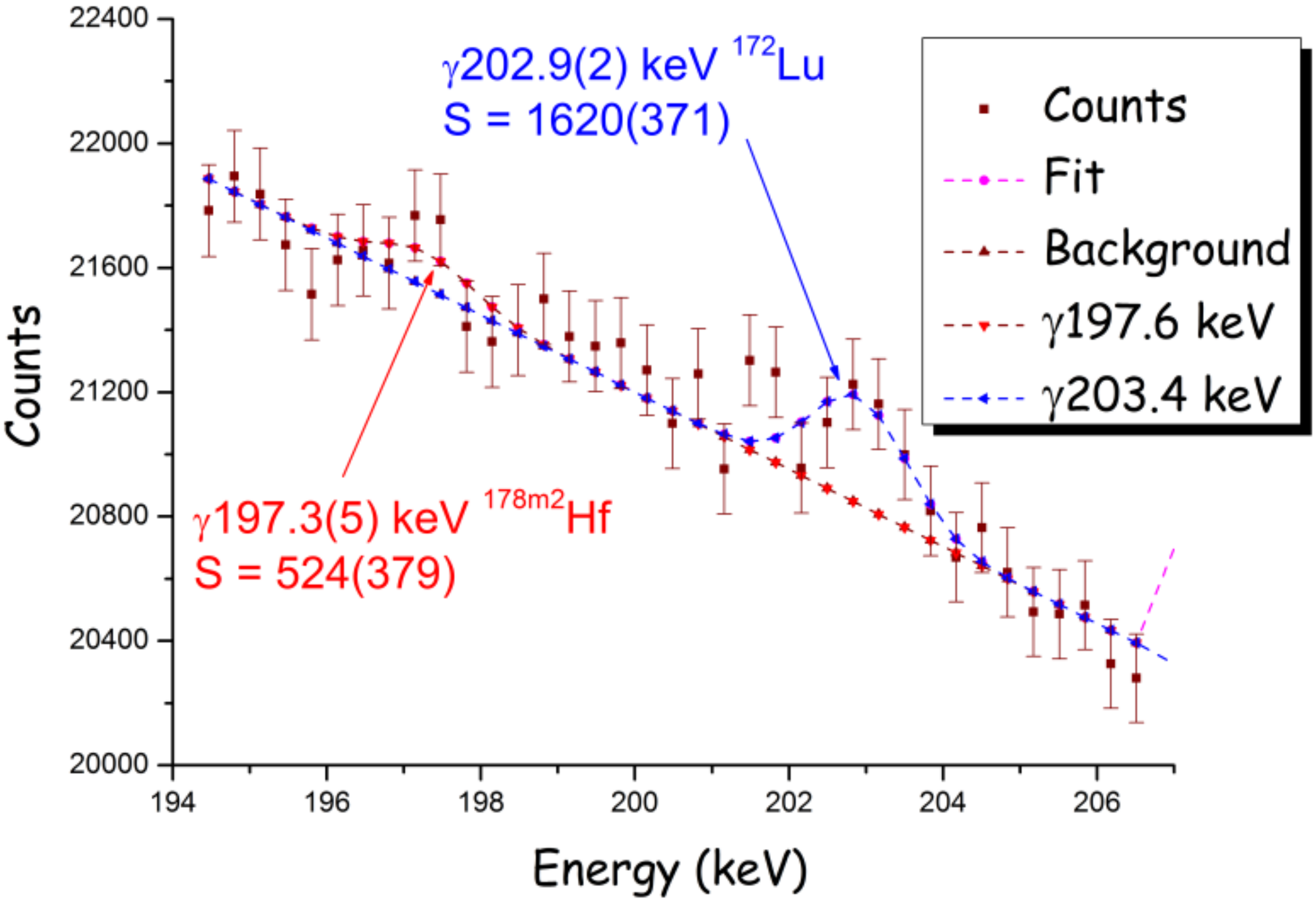

Fig. 12. Results of processing for the coincidence spectra measured by the anti-Compton spectrometer for about 3 months. Peaks of isotopes present in the target are marked in blue and dark green, while the $\gamma$197 keV peak is in dark red.

Naturally, in the coincidence spectrum our $\gamma$343 keV peak and the $\gamma$344 keV peak of $^{101}Rh$ can be attenuated differently, but it is precisely the suppression of the $\gamma$344 keV peak that should be maximal. The fact is that the transition corresponding to this peak is a separate branch of the electron capture of $^{101}Rh$ and goes directly to the ground state of $^{101}Ru$, i.e. it can only get into the coincidence spectrum by chance. On the other hand, such peak is ideal for detection in the anti-coincidence spectrum [7], however we have not observed it there. So the $\gamma$343 keV peak can not be the $\gamma$344 keV peak of $^{101}Rh$.

Additionally, to correctly determine the origin of all detected peaks, we used the Geant4 simulated [11] $\gamma$-spectra of nuclides present in the target, which have a significant number of $\gamma$-peaks in a wide energy range, namely $^{150}Eu$, $^{152}Eu$, $^{154}Eu$ and $^{172}Lu$. The measurement geometry used in the simulation fully corresponded to the measurement geometry of this experiment, including the filters applied. First of all, this allowed us to reliably identify all possible sum peaks in the $\gamma$-spectra of these nuclides, which is a rather non-trivial task for such complex decay schemes.

If we look closely at the Geant4 simulated $\gamma$-spectra of $^{150}Eu$, $^{152}Eu$, $^{154}Eu$ and $^{172}Lu$, it becomes clear that in the coincidence spectrum near our $\gamma$343 keV peak there are no other peaks except the $\gamma$344 keV peak of $^{152}Eu$ (Fig. 13). It is this peak that prevents us from obtaining more accurate and significant results.

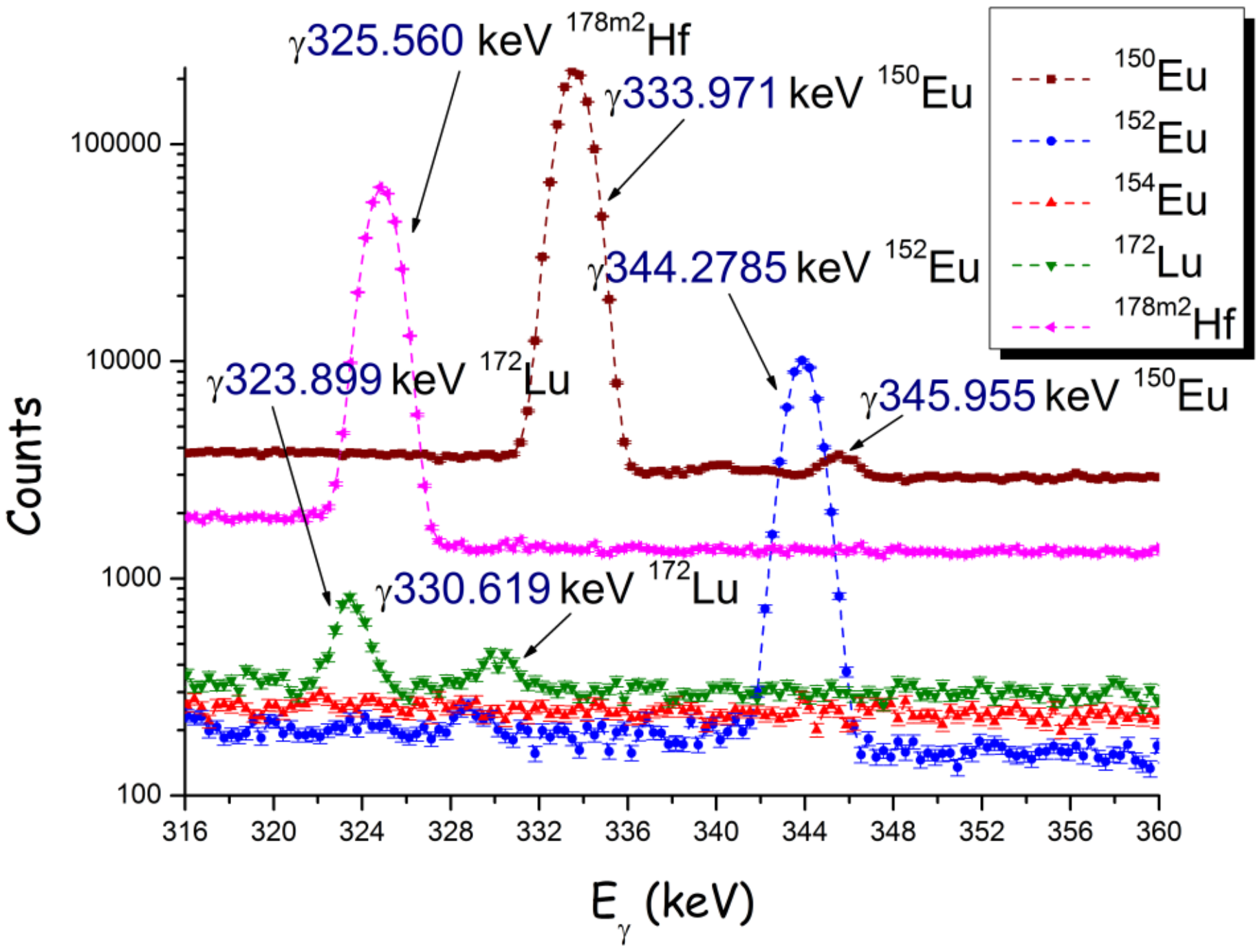

Fig. 13. Geant4 simulated γ-spectra of $^{150}Eu$, $^{152}Eu$, $^{154}Eu$ and $^{172}Lu$ in the energy range, where our γ343 keV peak is present.

Secondly, to verify the reliability of such modeling, a γ-spectrum of the $^{178m2}Hf$ isomer was also generated. As a result, in this spectrum, not only all γ-peaks that are present in the spontaneous decay scheme of the $^{178m2}Hf$ isomer (of course, with the exception of extremely weak ones), but also all peaks of double and even triple sums were clearly observed.

So we are certain that the γ343 keV peak cannot appear as a sum peak of $^{150}Eu$, $^{152}Eu$, $^{154}Eu$ or $^{172}Lu$. Moreover, in the generated spectra of these nuclides at energies of 342 ÷ 345 keV there are no irregularities or distortions of the background shape that could be perceived as something similar to a γ-ray peak.

We cannot see the population of the $11^-$ level of $8^-_2$ band due to the spontaneous decay of the $^{178m2}Hf$ isomer directly to this level as well. We can estimate the probability of such transition with an energy of 244 keV by comparing it with the intensity of the γ587 keV peak, which corresponds to the population of the $11^-$ level of $8^-_1$ band. For the intensity of the E5 transition, in the first approximation, we can apply the Weisskopf estimate $\lambda (EL) \sim E_\gamma^{2L+1}$. Then, at $L = 5$, for the ratio of the intensities of these transitions, we obtain $6.3 \times 10^{-5}$. Thus, the intensity of the γ244 keV transition should be less than $10^{-8}$ per decay, which is definitely below experimental detection possibilities.

Thus, there seem to be no other options for the origin of the γ343 keV peak. If this peak is not the result of the inelastic scattering of dark matter massive particles on the $^{178m2}Hf$ isomer, then it is either an unknown peak of any unknown nuclide or still statistical fluctuations. Therefore, further improvements are needed, which would include both increasing the efficiency of detection and increasing the measurement time.

Nevertheless, we could estimate the maximum sensitivity of such experiments. The population of the $11^-$ level of $8^-_2$ band due to the spontaneous decay of the $^{178m2}Hf$ isomer is $6 \times 10^{-5}$ per decay. Therefore, if we try to detect the increase in population (and, accordingly, depopulation) of this level by at least 1-2%, we will obtain the constraints on $T_{1/2} > (3.6 \div 5.2) \times 10^7$ y. If the constraints on $T_{1/2} > (3.5 \div 3.8) \times 10^5$ y correspond to the constraints on $\sigma_n < 10^{-28} \div$ $10^{-29}$ $cm^2$ [8], then we obtain the maximum constraints on $\sigma_n < 10^{-30} \div 10^{-31}$ $cm^2$. Thus, this is already approaching the sensitivity of experiments with $^{180m}Ta$, which currently reaches $\sigma_n < 10^{-31}$ $cm^2$ [14].

There is another interesting aspect of the experiments with the $^{178m2}Hf$ isomer, unlike the $^{180m}Ta$ isomer experiments. It is believed that the maximum energy that a DM paeticle can transfer to a nucleus during scattering cannot exceed 20 keV. Therefore, such inelastic scattering is unlikely to be accompanied by excitation of the nucleus, since the energy for this is most likely not enough. But near the $^{178m2}Hf$ isomer, such a level at a distance of < 20 keV may be, if we take into account its triggering by low-energy $\gamma$-rays or electrons [15-16]. This is also indicated by recent publications on this topic [17, 18]. So, the triggering of the $^{178m2}Hf$ isomer could be stimulated not only by low-energy $\gamma$-rays or electrons, but also by DM particles.

On the other hand, when attempting to experimentally detect $\gamma$-rays that cannot be emitted during the spontaneous decay of this isomer but might arise from the population of excited nuclear levels in $^{178}Hf$ due to the inelastic scattering of DM particles, the search for an enhancement of the already existing branch of the spontaneous decay of the isomer may not be the most promising. The difference in the excitation energies of the isomer and the state (available parameter space $\Delta E$), the population of which can be observed in the scattering process, also matters, limiting the maximum value of the mass-splitting $\delta M_\chi$ that can be probed for a given excited state. Therefore, it is quite possible that the search for the population of other states of $8^-_2$ band, for example, $10^-$ or $9^-$ levels, or even $8^-$ level of this band, may be more promising. However, at low masses $M_\chi$ the high spin levels, for which $\Delta E$ are small, can be perspective as well.

## 4. Conclusions and perspectives

In this work, we have reanalyzed and compared in detail all $\gamma$-spectra that were measured in our previous experiments on searching for DM using long-lived nuclear isomers. As a result, it was found that when the activity of the $^{178m2}Hf$ isomer target is less than 100 Bq, even in the conditions of the ultra-low background of the underground laboratory, it is not possible to detect the known, but very unlikely branch of the spontaneous decay of the isomer populating $11^-$ state of the $8^-_2$ band. Obviously, this requires either a very efficient measurement system or a much stronger isomer target.

In our last experiment, to further reduce the influence of background peaks and peaks of other isomers and nuclides present in our $^{178m2}Hf$ isomer target, the anti-Compton spectrometer was used in the coincidence mode. In the case of the $\gamma$343 keV peak corresponding to the transition, which depopulates the $11^-$ state of $8^-_2$ band, we were able to significantly weaken the most powerful $\gamma$344 keV peak of $^{152}Eu$, which is present in our target. As a result, although these peaks cannot be completely resolved, we have obtained much more reliable estimate of the area of the $\gamma$343 keV peak than from single $\gamma$-spectra. Moreover, if in the 1.5-month coincidence spectrum the confidence level of detection of this peak was about $2\sigma$, then in the 3-month coincidence spectrum the confidence level reached $4\sigma$.

On the other hand, if the $\gamma$343 keV peak does correspond to the spontaneous decay of the $^{178m2}Hf$ isomer, then there should also be the $\gamma$231 keV peak, which corresponds to the $\gamma$-transition that populates the $11^-$ level of $8^-_2$ band. Moreover, the intensity of the latter should be more than 4 times as high as the intensity of the $\gamma$343 keV peak. However, in our coincidence spectrum, such peak is not visible at all.

There is an alternative origin of the $\gamma$343 keV peak, namely, it could be the $\gamma$344 keV peak of $^{101}Rh$, since this nuclide is also present in our target. However, the $^{101}Rh$ contribution has completely been ruled out after investigating the $\gamma$198 keV peak expected to be more than two orders of magnitude stronger, but it was not found in the final coincidence spectrum.

Thus, even taking into account the small statistics that we managed to collect in the coincidence spectra, the $\gamma$343 keV peak could be the result of the inelastic scattering of DM massive particles on the $^{178m2}$Hf isomer. Naturally, there remains a chance that it could be an unknown peak or some statistical fluctuations. Therefore, for more reliable conclusions both increasing of the detection efficiency and longer-term measurements are obviously required.

As for further improvement of such experiments, first of all it is necessary to have a much stronger isomer target. This will significantly reduce the dependence on background conditions and will enable more optimal $\gamma$-$\gamma$ coincidence measurements.

Secondly, for efficient coincidences it is much better to have not the NaI-Ge detector system, but the Ge-Ge detector system along with not the simplified $\gamma$-$\gamma$ coincidences, but the fast-slow coincidences. The latter allows analysing not only the particular $\gamma$213+$\gamma$217 keV gated coincidences, but any available coincidences. For example, we could investigate the $\gamma$495 keV gated coincidences to further reduce the intensity of the 344 keV peak of $^{152}$Eu.

Thirdly, in order to get rid of other isomers and nuclides present in the $^{178m2}$Hf isomer target, radiochemical separation is very required. Then the only contaminant will be $^{172}$Hf, although it can be eliminated by either mass separation or significantly longer cooling times as well. For long-term measurements it is probably better to carry out such experiments in low background conditions of an underground laboratory.

Additionally, it should be underlined that there is a very effective technique and very important argument when analyzing the results of subsequent such experiments. Really, if sufficient sensitivity is achieved for the $\gamma$343 keV peak in future measurements, the study of the annual modulation of the peak counting rate can be considered to distinguish a possible signal induced by DM particles from a time-independent background with a different origin.

And finally, competitiveness of the search for inelastic scattering of DM massive particles on the $^{178m2}$Hf isomer and other promising DM searches should be compared more correctly. It would be very interesting, if not to conduct experiments with the Los Alamos $^{178m2}$Hf isomer target, then at least to simulate them to obtain the $T_{1/2}$ limits, and possibly the model-dependent constraints for the inelastic cross section on nucleon $\sigma_n$ as well.

## Acknowledgements

The authors are very grateful to Yuriy M. Ranyuk and his colleagues of the Kharkiv Institute of Physics and Technology for the $^{178m2}$Hf isomer target.

## Highlights

- Detecting the enhancement of extremely weak branches of the spontaneous decay of the $^{178m2}Hf$ isomer, which are accompanied by the population of $8^{-}_{2}$ band states, may be much more promising approach to the DM search.
- In the $\gamma$-$\gamma$ coincidence spectra for the area of $\gamma$343.3 keV peak, which corresponds to the population of $11^{-}$ state of the $8^{-}_{2}$ band, a more reliable, than in the single $\gamma$-spectra, estimate has been obtained – at the confidence level of about $4\sigma$.
- In such experiments the maximal constraints on $\sigma_n$ can reach $10^{-30} \div 10^{-31}$ $cm^2$, which is very close to the sensitivity of $^{180m}Ta$ isomer experiments.

## Keywords